\documentclass[a4paper,11pt]{article}
\usepackage{pos}
\usepackage{adjustbox}
\usepackage{booktabs}
\usepackage{lineno}

\title{Lepton Flavor Universality tests in tree-level b-hadron decays at LHCb}

\author*[a]{A. Hicheur}

\onbehalf{on behalf of the LHCb collaboration}

\affiliation[a]{Federal University of Rio de Janeiro (UFRJ),\\
  Rio de Janeiro, Brazil}

\emailAdd{hicheur@if.ufrj.br}

\abstract{In the Standard Model of particle physics, the three lepton flavors couple equally to the electroweak gauge bosons. This feature is exploited to probe any deviation from this behavior through the measurement of ratios of branching fractions of decays involving different lepton families. Though challenging to reconstruct, tree-level b-hadron decays to semileptonic final states are abundant at LHCb and are thus a privileged ground for such studies. This report presents the state of the art of these measurements as well as the expected prospects in the mid to long terms.}

\FullConference{43rd International Conference on High Energy Physics (ICHEP 2026)\\
30 July  to 5 August , 2026\\
Natal, Brazil\\}

\begin{document}
\maketitle

\section{Setting the stage}
\begin{figure}[htbp]
  \centering
   \includegraphics[width=0.2\textwidth]{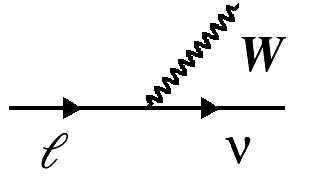}
   \includegraphics[width=0.2\textwidth]{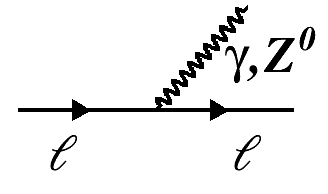}
\caption{Lepton - electroweak gauge bosons vertices in the Standard Model. }
   \label{fig:fc_currents}
\end{figure}

Standard Model (SM) weak interaction vertices in the lepton sector can be written schematically as $\ell W^{\pm}\nu$ and $\ell^+ (Z^{0},\gamma)\ell^-$ -- where $\ell$ represents any charged lepton $e,\mu,\tau$ and $\nu$ denotes generically a neutrino --, and are represented in Fig. \ref{fig:fc_currents}. The couplings to the gauge bosons $W, Z^0,\gamma$ are universal, i.e. they do not depend on the nature of the charged lepton or the neutrino flavor.

\begin{figure}[htbp]
  \centering
   \includegraphics[width=0.2\textwidth]{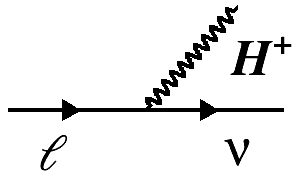}
   \includegraphics[width=0.2\textwidth]{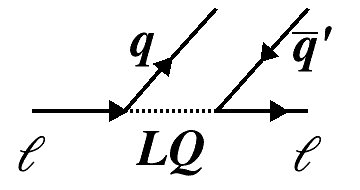}
\caption{Lepton - gauge bosons vertices in the (left) two-Higgs \cite{extended_Higgs} and (right) Leptoquarks \cite{Leptoquarks} theories.}
   \label{fig:fc_currents_NP}
\end{figure}

Several beyond-SM theories have introduced breakings to the lepton flavor universality (LFU) guaranteed by SM. Scenarios involving extended Higgs \cite{extended_Higgs}, leptoquarks \cite{Leptoquarks}, $W^\prime$ \cite{Wprime} or $Z^\prime$ \cite{Zprime} bosons allow for discrimination between the lepton flavors in the couplings. Fig. \ref{fig:fc_currents_NP} shows examples of vertices involving new mediating bosons.

To probe experimentally any possible LFU violation, the measurement of ratios of electroweak decays of a given particle to final states containing different lepton flavors is the indicated procedure. Since the $\tau$ lepton is more likely to couple to heavy particles, ratios of final states involving $\tau$ to those with an electron or a muon are privileged. Measurements of ratios of branching fractions of on-shell $W$ and $Z^0$ bosons to $\ell\nu$ and $\ell^+\ell^-$ (respectively), such as $\mathcal{B}(W\to\tau\nu_\tau)/\mathcal{B}(W\to (e/\mu)\nu_{e/\mu})$ have been performed at LEP \cite{LEP_Wratio} and LHC \cite{CMS_Wratio}, \cite{ATLAS_Wratio} experiments.

\begin{figure}[htbp]
  \centering
   \includegraphics[width=0.3\textwidth]{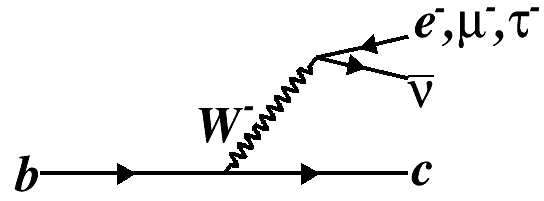}
\caption{Generic tree quark-level decay $b\to c\ell\bar{\nu}$ responsible for the hadron-level decay $H_b\to H_c\ell\bar{\nu}_\ell$.}
   \label{fig:btoclnu}
\end{figure}

In $b$-hadron physics, tree-level decays to semileptonic final states $b\to c\ell\bar{\nu}$ (Fig.\ref{fig:btoclnu}), mediated by an off-shell W, are used to measure the ratio:
\begin{equation}
\label{eq:RHc}
\mathcal{R}(H_c) = \frac{\mathcal{B}(H_b\to H_c\tau\nu_\tau)}{\mathcal{B}(H_b\to H_c(e/\mu)\nu_{e/\mu})}
\end{equation}
where $H_b$ and $H_c$ generically denote a beauty and a charm hadrons, respectively.

\section{$\mathcal{R}(H_c)$: considerations about predictions}
Deriving the branching fraction of decays such as $H_b\to H_c\ell\bar{\nu}_\ell$ requires the calculation of the matrix element $\langle H_c\ell\nu |O_{eff}|H_b\rangle$ where $O_{eff}$ is an effective operator (Hamiltonian). Up to small corrections, the matrix element can be factorized into leptonic and hadronic parts:
\begin{equation}
\langle H_c\ell\nu |O_{eff}|H_b\rangle = \langle \ell\nu |O_{lept}|0\rangle \langle H_c |O_{had}|H_b\rangle
\end{equation}
The hadronic part $\langle H_c |O_{had}|H_b\rangle$ is derived non-perturbatively using techniques such as Lattice QCD (LQCD) or QCD Sum Rules (QCDSR). The typical error budget for this element is of the order of 10\%. However, the advantage of using the ratio as defined in equation \ref{eq:RHc} allows for cancellations and the minimization of uncertainties.

Table \ref{tabs:RHc_preds} shows SM-based predictions for different $\mathcal{R}(H_c)$ ratios.
\begin{table}[htb]
  \caption{SM-based predictions on $\mathcal{R}(H_c)$ for different hadron species.}
 \label{tabs:RHc_preds}
 \begin{adjustbox}{center}
 \begin{tabular}{l|c|c|c}
   \toprule
   $H_b$        & $H_c$  & $\mathcal{R}(H_c)$ pred & reference \\
   \midrule   
   $B^{0,+}$       & $D^{0,+}$ & $0.299\pm0.003$ & \cite{RHc_preds}:a\\
    $B^{0,+}$     & $D^{*(0,+)}$ & $0.252\pm0.003$ & \cite{RHc_preds}:b\\
    $B_s^{0}$       & $D_s$ & $0.299\pm0.004$ & \cite{RHc_preds}:c\\
    $B_s^{0}$       & $D_s^*$ & $0.251\pm0.003$ & \cite{RHc_preds}:c\\    
    $B_c$       & $J/\Psi$ & $0.260\pm0.003$& \cite{RHc_preds}:d\\   
    $\Lambda_b$ & $\Lambda_c$ & $0.324\pm0.004$ &\cite{RHc_preds}:e\\
   \bottomrule
 \end{tabular}
 \end{adjustbox}
\end{table} 

All the predictions are at the 1\% level, which provides a sensitive tool to probe any deviation. Conventionally, $\mathcal{R}(D^{0,+})$ and $\mathcal{R}(D^{*(0,+)})$ are generically noted  $\mathcal{R}(D)$ and $\mathcal{R}(D^{*})$.

\section{$H_b\to H_c\ell\bar{\nu}_\ell$ reconstruction and $\mathcal{R}(H_c)$ measurement in LHCb}

\begin{figure}[htbp]
  \centering
   \includegraphics[width=0.7\textwidth]{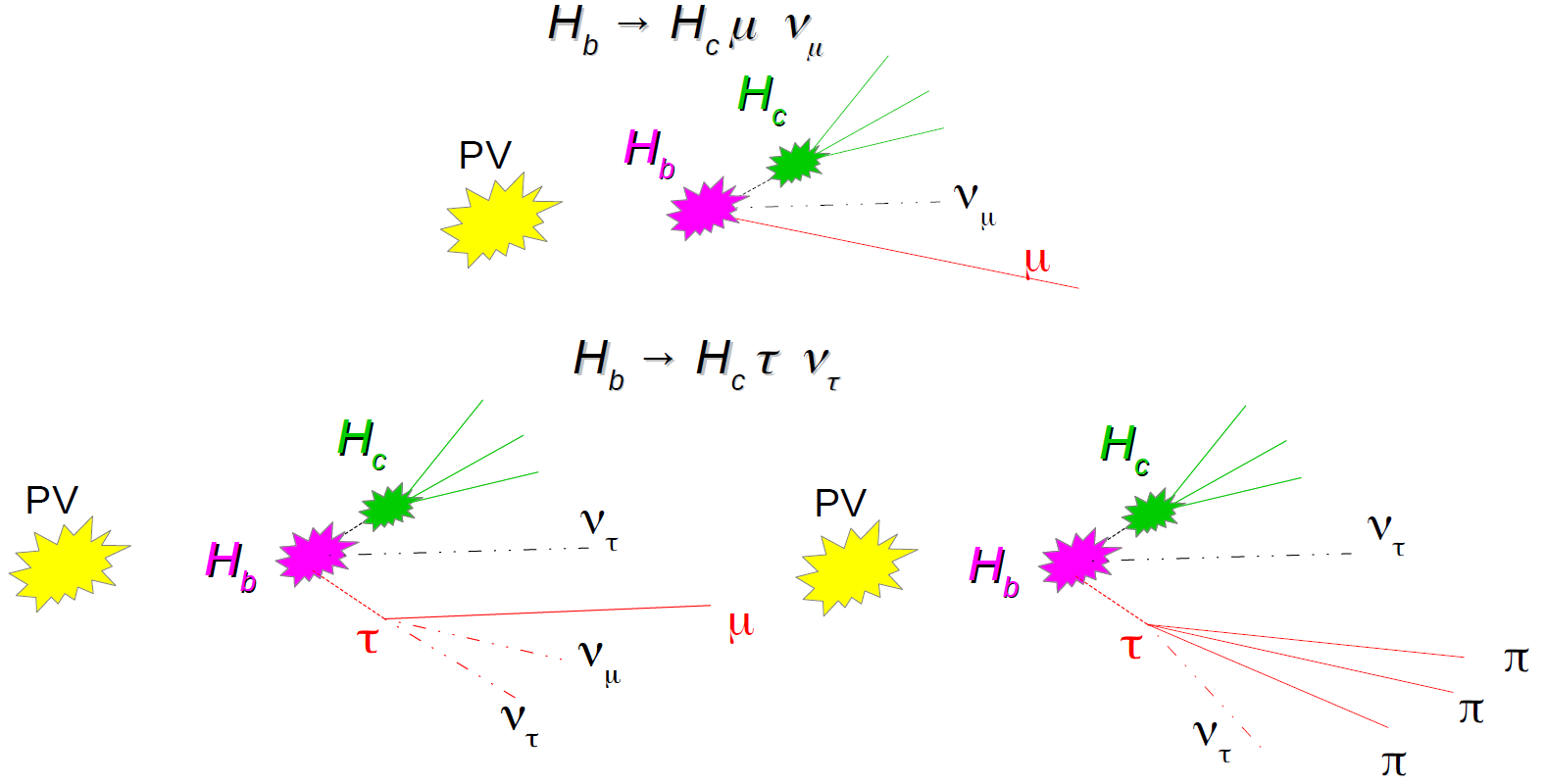}
\caption{Topologies of the $H_b\to H_c\ell\bar{\nu}_\ell$ decays reconstructed in LHCb. PV refers to primary vertex.}
   \label{fig:HbtoHclnu_topologies}
\end{figure}

Experimentally, the ratio in equation \ref{eq:RHc} is determined in two ways: using the $\tau$ muonic decay, $\tau\to\mu\bar{\nu}_\mu\nu_\tau$ and in this case both the numerator and the denominator have the same final state and are measured at once, or through the $\tau$ hadronic three-prong decay $\tau\to\pi\pi\pi(\pi^0)\nu_\tau$. In the latter case, experimental minimization of systematic uncertainties requires the yield $N(H_b\to H_c\tau(\to\pi\pi\pi(\pi^0)\nu_\tau)\nu_\tau)$ be determined relative to a decay with the same particles in the final state, typically $H_b\to H_c H_c^\prime(\to\pi\pi\pi)$ or prompt $H_b\to H_c \pi\pi\pi$. The price implied by this optimization is the use of the branching fractions $\mathcal{B}(H_b\to H_c\mu\nu_{\mu})$ and $\mathcal{B}(H_b\to H_c [H_c^\prime(\to\pi\pi\pi)/\pi\pi\pi])$ as external measurements. Figure \ref{fig:HbtoHclnu_topologies} shows the different decay topologies.

The reconstruction of decays involving neutrinos is particularly challenging with the LHCb detector being a forward spectrometer where missing energy/momentum cannot be used. This is compensated by the excellent vertex resolution provided by the Vertex Locator.
To calculate the kinematic variables $q^2 = m^2(\ell\nu) = (p(H_b)-p(H_c))^2$ and $m_{miss}^2 = (p(H_b)-p(H_c)-p(\ell))^2$, the four-momentum of the $H_b$ hadron needs to be estimated. For this to be performed, the flight vector linking the accurately measured primary and $H_b$ decay vertices, and the angle it forms with the beam line are two fundamental quantities to approximate $\vec p(H_b)$ and its magnitude. The approximation allows for a $q^2$ determination with a typical resolution of 15-20\%, sufficient to separate the different fit components. The lepton energy in the $H_b$ (pseudo-)rest frame, $E_\ell^*$ is also used in the muonic analyses to discriminate between hard (direct) and soft (from $\tau$) muons (or electrons). For hadronic $\tau$ decays instead, the lifetime inferred from the three-prong vertex is used as a discriminating variable.

In what follows we shall consider highlights of recent advances in the $\mathcal{R}(H_c)$ measurements.
\section{Status of the $\mathcal{R}(D)-\mathcal{R}(D^*)$ puzzle}
\begin{figure}[htbp]
  \centering
   \includegraphics[width=0.7\textwidth]{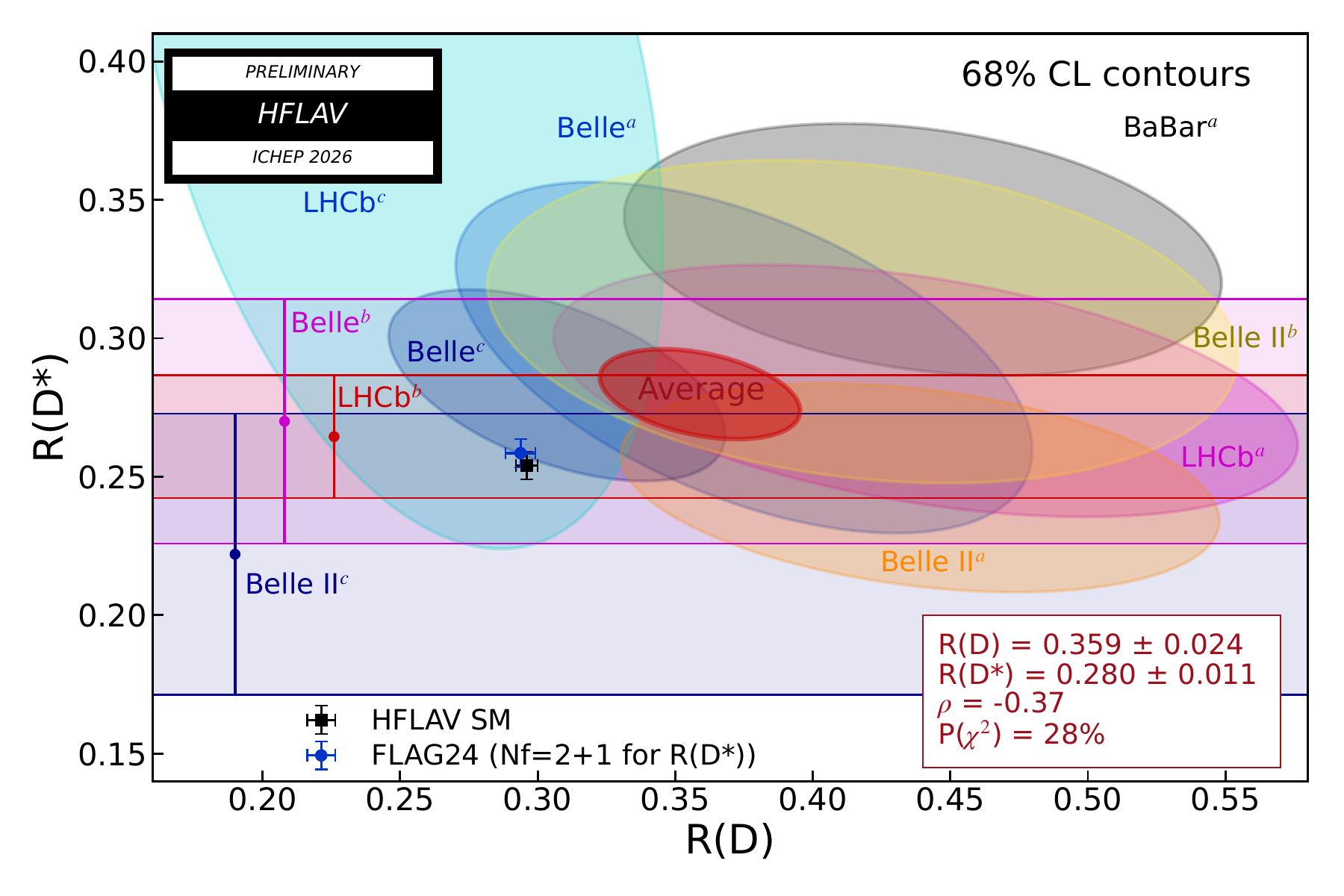}
\caption{$\mathcal{R}(D)-\mathcal{R}(D^*)$ 68\% Confidence Level contours from various experiments and global average \cite{hflav_august2026}.}
   \label{fig:rdrdstar}
\end{figure}

Figure \ref{fig:rdrdstar} \cite{hflav_august2026} shows the confidence level contours of measurements from various experiments in the  $\mathcal{R}(D)-\mathcal{R}(D^*)$ plane. The figure also includes the experimental world average using measurements with a good compatibility (reasonable $\chi^2$ probability). The tension with the SM-based predictions is at the level of 3.7$\sigma$. The most recent LHCb measurements used in the average come from a combined muonic $\mathcal{R}(D^0)-\mathcal{R}(D^{(*)+})$ with non-reconstructed $D^{*+} \to D^0X$ \cite{lhcb_RDRDstar_last}:a (Run 1), a hadronic $\mathcal{R}(D^{*+})$ with $D^{*+} \to D^0\pi^+$ \cite{lhcb_RDRDstar_last}:b (partial Run 2),  and a combined muonic $\mathcal{R}(D^+)-\mathcal{R}(D^{*+})$ with $D^{*+} \to D^0\pi^+$ \cite{lhcb_RDRDstar_last}:c (Run2) analyses.
\section{Updated $\mathcal{R}(J/\psi)$ muonic measurement}
\begin{figure}[htbp]
  \centering
   \includegraphics[width=0.7\textwidth]{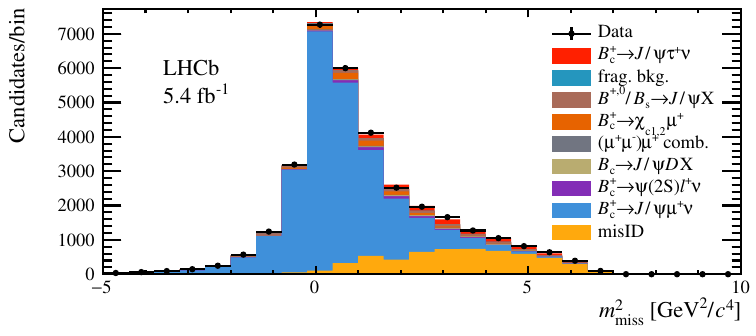}
\caption{$m_{miss}^2$ projection of the multidimensional fit to the $B_c\to J/\Psi\ell\nu$ decays.}
   \label{fig:Rjpsi_missm2}
\end{figure}

The LHCb collaboration has recently published an upgrade of the $B_c\to J/\psi(\to\mu\mu)\tau(\to\mu)\nu$ analysis performed with Run 2 data \cite{lhcb_Rjpsi}:a. The main background originates from decays of lighter mesons, $B^{0,+}\to J/\psi X$ where one of the particles in X is misidentified as a muon (misID). Since the decay time of $B_c$ is about a third of that of $B^{0,+}$, this variable is crucial to discriminate against misID.  With respect to the Run 1 result \cite{lhcb_Rjpsi}:b, improvements were brought to the misID and combinatorial backgrounds rejection and modeling. A simultaneous fit to $m_{miss}^2$, the decay time and a variable encoding the 2D binning in the plane $(E_\mu^*,q^2)$ led to the measurement $\mathcal{R}(J/\psi) = 0.51\pm0.12(\mathrm{stat})\pm0.08(\mathrm{syst})$, 1.8$\sigma$ away from the SM-based prediction (Table \ref{tabs:RHc_preds}). Figure \ref{fig:Rjpsi_missm2} shows the $m_{miss}^2$ projection of the fit.
\section{An unexpected $\mathcal{R}(D^{**})$ measurement}
In an analysis aiming at measuring $\mathcal{R}(D^{*+})$ using the hadronic $\tau$ mode, a remnant background from decays with an extra pion, $B^-\to D^{*+}\pi^-\tau\nu_\tau$ had to be accounted for in the fit. The control of this background required its measurement and led to a dedicated analysis using Run 1+2 data \cite{lhcb_Rdstdst}:a. Examining the invariant mass $m(D^{*+}\pi^-)$, the decay was found to be dominated by $D^{**0}\to D^{*+}\pi^-$ resonances, mostly $D_1(2420)^0$ then $D_2^*(2460)^0$, and a small contribution of the broad $D_1^\prime(2400)^0$ state. Using $B^-\to D^{**0}D_s^{(*)}(\to3\pi)$ as normalization channels, the LFU ratio for $D^{**0}$ is measured to be $\mathcal{R}(D_{1,2}^{**0})=0.13\pm0.03\mathrm{(stat)}\pm0.01\mathrm{(syst)}\pm0.02\mathrm{(ext)}$ where the last uncertainty refers to external branching fractions. This result is compatible with an existing SM-based prediction, $0.09\pm0.02$ \cite{lhcb_Rdstdst}:b.
\section{Summing up and looking forward}
Though not initially planned in the original physics TDRs, the tree-level semileptonic decays were successfully measured by the LHCb collaboration who covered most of the ground states of the known $b$ hadrons as far as the LFU ratios are concerned ($\mathcal{R}(\Lambda_c)$ was measured a few years ago \cite{R_Lambdac} and $\mathcal{R}(D_s^{(*)})$ analyses are ongoing). The Run 1+2 dataset (amounting to an integrated luminosity of 9 $\mathrm{fb}^{-1}$) turned out to be a laboratory to validate the recovery of the neutrino information in the configuration of a forward arm spectrometer. This triggered an impressive set of competitive world-class (some of them first-time) results with uncertainties down to the levels of 10\% and 20\% for $\mathcal{R}(D^*)$ and $\mathcal{R}(D)$, respectively, and an intriguing tension with SM-based predictions. With the ongoing analysis of the Run 3 dataset (37 $\mathrm{fb}^{-1}$ recorded) and the foreseen Run 4 and Run 5 ones, the achieved LHCb precision is expected to reach the percent level for $\mathcal{R}(D)-\mathcal{R}(D^*)$, and below 10\% for the other hadron species \cite{R_prospects}. With such accuracies, more insights on possible beyond SM effects could then be gained.\\

\textbf{\textit{Acknowledgement: financial support from CNPq, INCT CERN-Brasil and the ICHEP 2026 Local Organising Committee is gratefully acknowledged.}}

\end{document}